# Doping-Controlled Ultrafast Nonlinear Dynamics in Organic Conductive Polymers

W. Jaffray[1], S. Stengel[1], D. de Ceglia[2], P. Franceschini[2], V. M. Demartis[2], M. Gherardi[3], M. Bollani[3], Z. M. Kovács-Vajna[2], A. Tognazzi[4], L. Carletti[2], M. Scalora[1], C. De Angelis[2], F. Torricelli[2], M. Ferrera[1,*], and M.A. Vincenti[2,*]

*[1]Institute of Photonics and Quantum Sciences Heriot-Watt University, SUPA Edinburgh, EH14 4AS United Kingdom*
*[2]Department of Information Engineering - University of Brescia, 25123 Brescia, Italy*
*[3]Institute for Photonics and Nanotechnologies - Consiglio Nazionale delle Ricerche (CNR), LNESS Laboratory, Como, Italy*
*[4]Università degli studi di Palermo, Viale delle Scienze, Palermo 90128, Italy*
*maria.vincenti@unibs.it, *m.ferrera@hw.ac.uk

Ultrafast control of refractive index is a key requirement for time-varying photonics, optical switching, and high-speed modulation. Epsilon-near-zero materials offer a powerful route to enhance light-matter interactions, but their nonlinear dynamics have been explored primarily in inorganic transparent conducting oxides, where control over the material response after fabrication remains limited. Organic conducting polymers provide a distinct opportunity: their carrier density, conductivity, and dielectric function can be chemically reconfigured. Here, we show that this material tunability enables direct control of the speed and strength of ultrafast refractive-index modulation in PEDOT:PSS near its epsilon-near-zero region. By comparing pristine and ethylene-glycol-treated films, we establish how doping reshapes the electronic response and carrier relaxation pathways, producing a faster, stronger and broader-band nonlinear modulation. We further show that pump tuning provides an additional optical control parameter, allowing the magnitude and spectral profile of the transient dielectric response to be selected. These results identify PEDOT:PSS as a dynamically tailorable nonlinear medium in which chemical processing and optical excitation jointly define the timescale, amplitude, and spectral character of the response. Organic conducting polymers therefore emerge as complementary epsilon-near-zero platforms for transparent, solution-processable, and ultrafast time-varying photonic systems.

## Introduction

Transparent Conducting Oxides (TCOs) and organic conducting polymers such as Poly(3,4-ethylenedioxythiophene) polystyrene sulfonate (PEDOT:PSS) are among the most widely used materials in optoelectronic applications due to their unique combination of electrical conductivity and optical transparency. Owing to its combined transparency and adjustable work function, PEDOT:PSS is widely used for integrated transparent electrodes[1,2], which are crucial for the performance and aesthetics of optoelectronic devices[3]. PEDOT:PSS has been also widely used for organic light-emitting diodes, organic photovoltaics, electrochromic devices, and sensors[4,5]. In the broader area of organic electronics, PEDOT:PSS’s role extends to flexible displays, wearable electronics, and bioelectronic devices[6]. Its success in these areas stems from its ease of processing from aqueous dispersion as well as cost-effective manufacturing through large-area, high-throughput fabrication techniques (e.g., spray coating, slot-die coating, and inkjet printing[7,8]), providing a significant advantage over conventional inorganic transparent conductors[9].

Moreover, the biocompatible nature of PEDOT:PSS also makes it an excellent candidate for biomedical devices, such as neural interfaces and biosensors[10]. One of the most interesting aspects of PEDOT:PSS is its tunability over a wide set of parameters: by varying the ratio of PEDOT to PSS or incorporating secondary dopants, the electrical, optical, and mechanical properties of PEDOT:PSS can be finely adjusted to meet specific application requirements[11-13]. Commercially available PEDOT:PSS formulations (e.g., Clevios™ by Heraeus) are also readily available in various grades tailored for different conductivity and transparency needs. Furthermore, PEDOT:PSS conductivity can be modulated by injecting mobile ionic species originating from an adjacent electrolyte[14] to achieve intriguing functionalities like spatially tunable graded index profiles[15] or dynamic beam steering[16]. Ion injections can also be exploited to realize tunable Mie[17] or plasmonic resonators[18] or, more generally, tunable metadevices[19-21]. The inorganic counterpart of those polymers, namely TCOs, includes materials such as indium tin oxide (ITO) and aluminum-doped zinc oxide (AZO). These materials have also been extensively employed as transparent electrodes in display technologies, touchscreens, and photovoltaic devices[22-25]. Their success comes from their exceptional electrical conductivity and high optical transmittance in the visible spectrum, making them central components in modern electronic and photonic devices[26].

One aspect that TCOs and transparent conducting polymers have in common is the possibility to tune the wavelength where the real part of the dielectric permittivity crosses zero, also known as the epsilon-near-zero (ENZ) region, adopting different fabrication strategies, such as playing with doping levels or following post-fabrication annealing procedures[27-32]. Regardless of the chosen material and its physical origin (natural or artificially engineered), the ENZ region has garnered significant attention from the scientific community due to the wide array of applications such as super-coupling, wavelength stretching, phase front freezing and electric field expulsion, to name a few[33-40]. Moreover, in the same ENZ region, TCOs have been also extensively studied for their nonlinear optical properties, positioning them as promising candidates for ultrafast and all-optical device applications[41-52]. Unlike conventional nonlinear materials, which often exhibit a trade-off between response speed and modulation depth, TCOs demonstrate exceptional performance in terms of ultrafast carrier dynamics and strong optical nonlinearity[53-55], along with enhanced nonlinearities and frequency generation capabilities[56-61]. As a result, their transient optical response has been broadly investigated, revealing their potential for high-speed optical switching[62,63], signal processing[64], and ultrafast photonics[65,66].

Recent studies have started to extend this ENZ nonlinear-optics framework to organic conducting polymers. In particular, Hu et al. demonstrated that chemically modified PEDOT:PSS can exhibit ENZ wavelengths spanning from the mid-infrared to the visible range, and reported large degenerate nonlinear coefficients in EG-modified PEDOT:PSS near the telecom band, supported by z-scan and pump-probe measurements[67]. This work established PEDOT:PSS as a promising organic ENZ nonlinear material and attributed the enhanced response to polaronic and bipolaronic transitions in the polymer. More recently, Liu et al. reported dynamic tuning of the ENZ wavelength in conductive PEDOT:PSS films through optically induced polaron excitation, demonstrating a sizeable transient ENZ shift and sub-picosecond polaron buildup and decoupling dynamics[68]. Together, these works clearly show that PEDOT:PSS can support large nonlinear optical responses and ultrafast ENZ dynamics. *However, an important question remains open: how can the ultrafast nonlinear response of PEDOT:PSS be engineered as a controllable optical function rather than simply measured as a material property?* In particular, while previous studies have established the existence of large nonlinear coefficients, polaron-mediated transient dynamics, and dynamic ENZ-wavelength shifts, the use of material doping as a design parameter to control the speed, strength, and spectral character of refractive-index modulation has not yet been addressed. This distinction is central for time-varying photonics, where the relevant figure of merit is not only the magnitude of the nonlinear response, but also its recovery time, nonlinear bandwidth, damage tolerance, and the ability to tailor the transient dielectric function under controlled excitation conditions.

A fundamental difference between TCOs and organic conducting polymers lies in their charge transport properties: TCOs are typically n-type materials, where charge carriers are electrons, whereas PEDOT:PSS is an effective p-type material, where charge carriers are holes. This intrinsic difference in carrier type leads to distinct optical and electronic behaviors, particularly in the context of ultrafast optical applications. In inorganic ENZ materials, the ultrafast optical response is commonly associated with hot-electron dynamics, intraband excitation, and changes in carrier effective mass. In PEDOT:PSS, instead, the response is strongly influenced by the coexistence of free-carrier transport, polaronic and bipolaronic states, carrier scattering, and doping-dependent structural reorganization. These features provide an additional degree of freedom: chemical processing can reshape both the equilibrium dielectric function and the nonequilibrium relaxation pathways that determine the temporal response.

In this study, we adopt a time-resolved spectroscopy technique (Figure 1) to investigate the sub-picosecond nonlinear dynamics of PEDOT:PSS films with different doping levels, assessing their impact on carrier relaxation, transient optical conductivity, and refractive-index modulation. We compare two PEDOT:PSS thin films with different characteristics (i.e., pristine and ethylene-glycol-treated) with the purpose not only to engineer their intrinsic carrier concentration and ENZ spectral position, but most importantly to assess their ultrafast response time and nonlinear bandwidth. By combining extended spectroscopic ellipsometry, time-resolved optical measurements, and a comprehensive physical model of the transient dielectric response, we directly connect doping-induced changes in the electronic structure to the observed speed and magnitude of the nonlinear modulation.

Our results show that ethylene-glycol treatment leads to a faster transient optical response, demonstrating that doping can be used as an effective control parameter to tailor the ultrafast refractive-index modulation of PEDOT:PSS. We further show that pump tuning relative to the ENZ region provides an additional optical degree of control over the magnitude and spectral profile of the transient dielectric response. Finally, a performance comparison between PEDOT:PSS and TCO films is performed with respect to their transient nonlinear response, absorption properties, and damage threshold. Rather than positioning PEDOT:PSS as a direct replacement for inorganic ENZ materials, our results identify organic conducting polymers as complementary, solution-processable, and dynamically tailorable platforms for time-varying photonics, where material processing and optical excitation can jointly define the timescale, amplitude, and spectral character of the optical response.

## Results

A near-normal incidence pump-probe setup (see Figure 1) is employed in its degenerate configuration (i.e., incident pump and probe waves have same wavelength) to investigate the transient nonlinear transmission and absorption properties of two different PEDOT:PSS films, a 136 nm-thick film derived from a pristine PEDOT:PSS solution (from here on named sample PP) and a 170 nm-thick film where PEDOT:PSS solution was mixed with 5 vol% ethylene glycol (EG) to modify carrier transport properties (from here on named sample PPEG). The employed source emitted optical pulses at a repetition rate of 10 Hz and provides wavelength tuneability in the range 1100 - 1600 nm with pulse duration of 90 fs. We note that, while the nonlinear properties of PEDOT:PSS have been assessed by pumping the material in the polaron/bipolaron region[67,68], our experiments differ in that they are conducted by directly pumping the films within the ENZ spectral window, so that the nonlinear dynamics could be fairly compared with the numerous experiments performed on TCOs[62-66]. A delay stage in the probe arm allows for controlling the pump-to-probe time delay while a pump-to-probe spot size ratio of 25:1 is used to ensure optical uniformity.

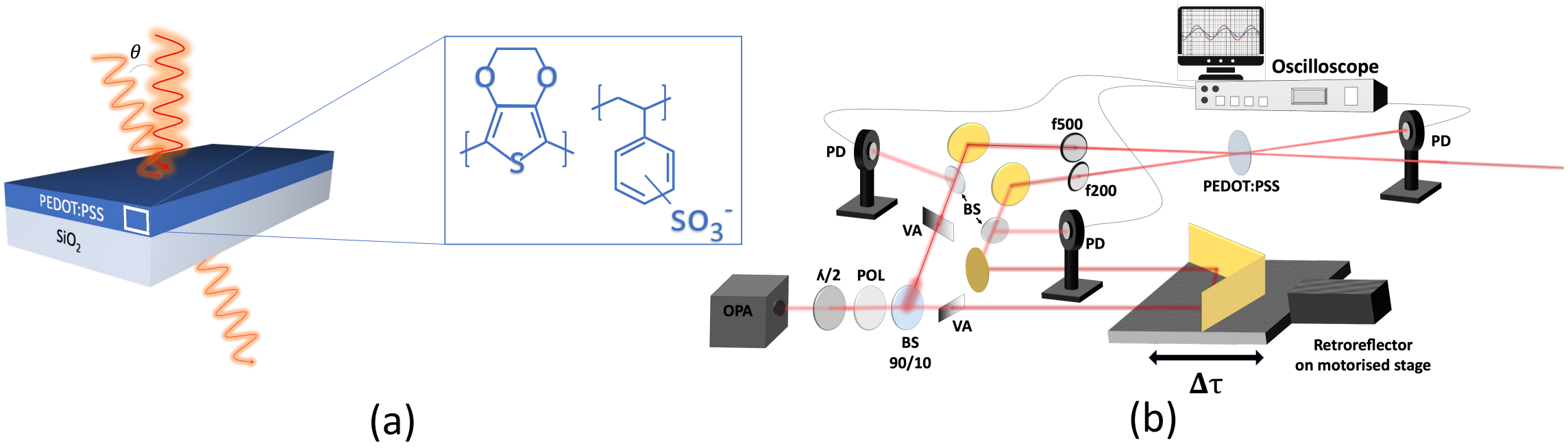

Figure 1 - Sketch of the experimental setup highlighting the pump-probe configuration used to investigate the ultrafast nonlinear dynamics of PEDOT:PSS films. (a) Cartoon of a film of PEDOT:PSS, deposited on top of a silica glass substrate, tested in a degenerate pump/probe configuration at almost normal incidence ($\theta < 5°$). (b) Detailed layout of the pump/probe experimental set-up where a near infrared train (repetition rate = 10 Hz) of ultrafast (90 fs) optical pulses, generated by an optical parametric amplifier (OPA) and tuned in the ENZ region, are split into a pump and a probe lines, the latter inclusive of a delay stage. Transmission measurements are then collected as a function of the temporal delay $\tau$ between pump and probe to infer material transmissivity.

Both samples were optically characterized at equilibrium by spectroscopic ellipsometry over an extended spectral range from 350 to 1700 nm, before investigating their nonlinear response. The complex dielectric permittivity of pristine PEDOT:PSS and EG-treated PEDOT:PSS was retrieved using a Drude-Lorentz model, as described in the Methods section and Supplementary Note 2. The resulting real and imaginary parts of the dielectric permittivity are shown in Figure 2(a) and (b). The extracted dielectric functions show that EG treatment induces a pronounced blue-shift of the ENZ region, consistent with the increase in carrier density caused by dopant addition[16,27-29] and confirmed by electrical characterization. At the same time, the PPEG film exhibits a slightly lower imaginary permittivity in the spectral region of interest, indicating that the increase in carrier concentration is accompanied by reduced damping and improved carrier transport. EG treatment therefore modifies both the ENZ spectral position and the loss landscape of the material. Transmittance spectra have also been measured in the ENZ region (see Supplementary Note 1). We note that, although EG treatment slightly reduces $\mathrm{Im}(\varepsilon)$ in the spectral range of interest, the corresponding transmittance does not increase because it is determined by the full thin-film optical response rather than by material loss alone. In our samples, the PPEG layer is thicker than the pristine PEDOT:PSS layer, increasing the effective optical path through the absorbing medium. The lower transmittance of PPEG therefore results from the interplay between increased film thickness, the shifted ENZ condition, and modified reflection, despite its reduced intrinsic optical loss.

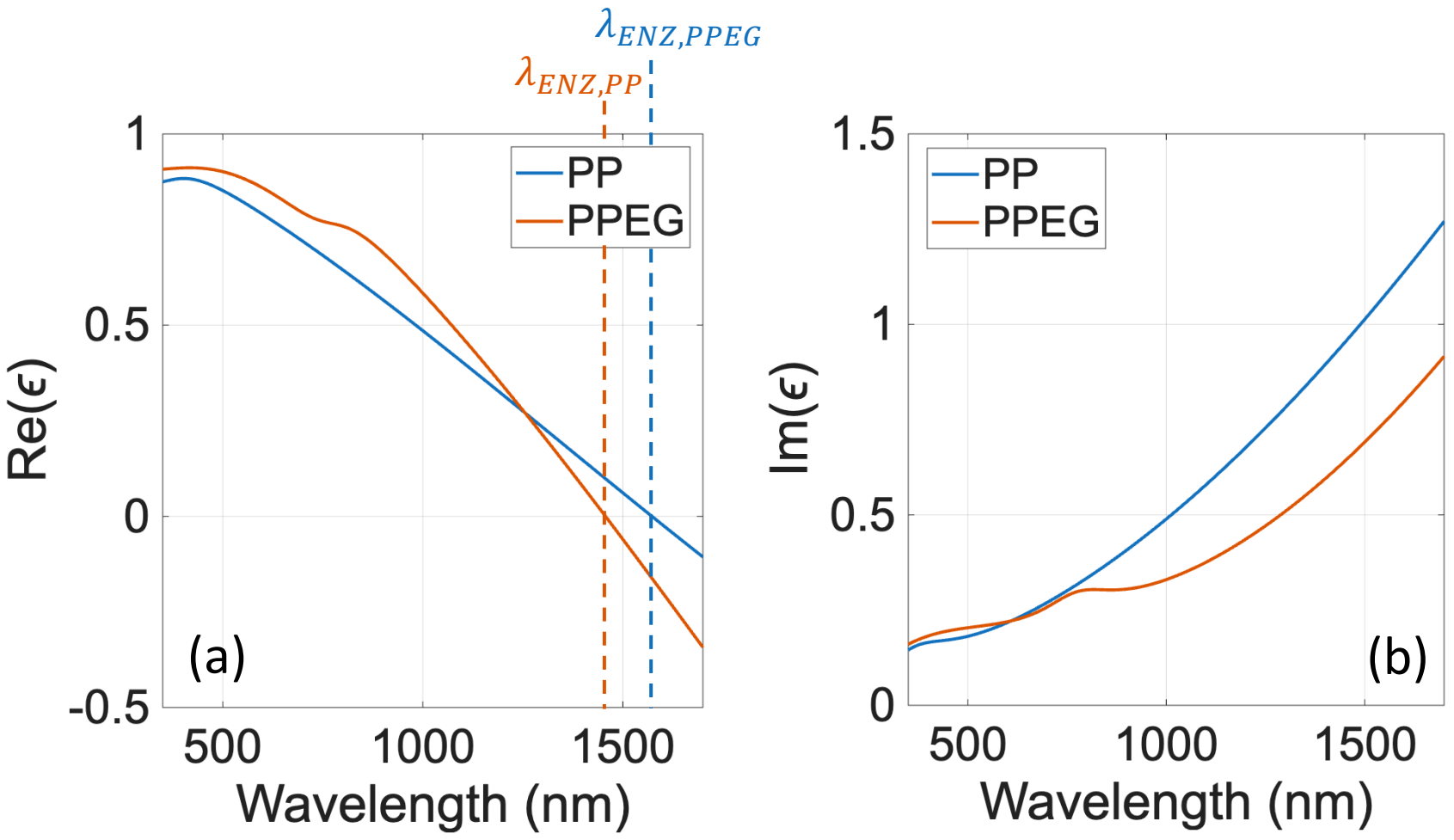

Figure 2 - Linear characterisation of tested samples (PP stands for pristine PEDOT:PSS; and PPEG stands for PEDOT:PSS doped with EG). (a) Real and (b) imaginary part of the dielectric permittivity extracted from broadband ellipsometric measurements (see Supplementary Note 2).

We measure the time-dependent out-of-equilibrium transmittance $T(\tau)$, i.e., the sample transmittance monitored by the probe pulse at delay time $\tau$ after pump excitation. Figures 3(a) and (b) show the spectrally integrated (over the whole probe spectral bandwidth) transient transmittance for both PP and PPEG samples, respectively, together with our theoretical prediction of the nonlinear dynamics (see Discussion section for the details of the nonlinear model). From these curves we can see that both samples show ultrafast behaviour with the associated excitation and relaxation time constants, respectively estimated *via* our numerical model to be $\tau_{ex,PP} = 100\ fs$; $\tau_{re,PP} = 700\ fs$; $\tau_{ex,PPEG} = 90\ fs$; $\tau_{re,PPEG} = 100\ fs$. Moreover, Figure 3 (c) and (d) show the relative maximum (i.e., perfect pump-to-probe spatial and temporal overlap, $\tau = 0$ ) change in transmittance as a function of the test wavelength for both samples and for two different pump irradiance values ($6\ GW/cm^2$ and $12\ GW/cm^2$). For the plots in Figure 3(c) and (d), it is worth mentioning that the changes in transmittance have been normalised by the coupling coefficient at the air/PEDOT:PSS interface to account for the effective power entering the film. From the combined insights of Figure 2 and Figure 3, a few key comments arise: (i) The PPEG sample has higher plasma frequency (lower ENZ wavelength - $\lambda_{ENZ,PPEG} = 1460\ \text{nm} < \lambda_{ENZ,PP} = 1565\ \text{nm}$) and an expected lower scattering rate due to its higher mobility (see Supplementary Note 2 for a complete set of fitting parameters for both films); (ii) the introduction of EG in the fabrication process considerably shortens the carrier relaxation time; this can be largely attributed to the increased charge carrier mobility that we measured to be $\mu_{PP} = 7.64 \cdot 10^{-3}\ \text{cm}^2\ \text{V}^{-1}\ \text{s}^{-1}$ for the undoped sample and $\mu_{PPEG} = 1.53\ \text{cm}^2\ \text{V}^{-1}\ \text{s}^{-1}$ for the EG-doped film (see Supplementary Note 3); (iii) the nonlinear modulation of the transmitted probe is higher for the PPEG sample reaching a maximum contrast of about 10% ($\Delta T = T(\tau = 0) - T(\tau << 0)$), which is fundamentally limited by the material damage threshold (slightly above $12\ \text{GWcm}^{-2}$ at $1500$ nm); (iv) the nonlinearly induced transmittance changes increase as we approach the cross-over wavelength, at which they are maximised. This is also aligned with previous studies on ENZ nonlinearities in TCOs.

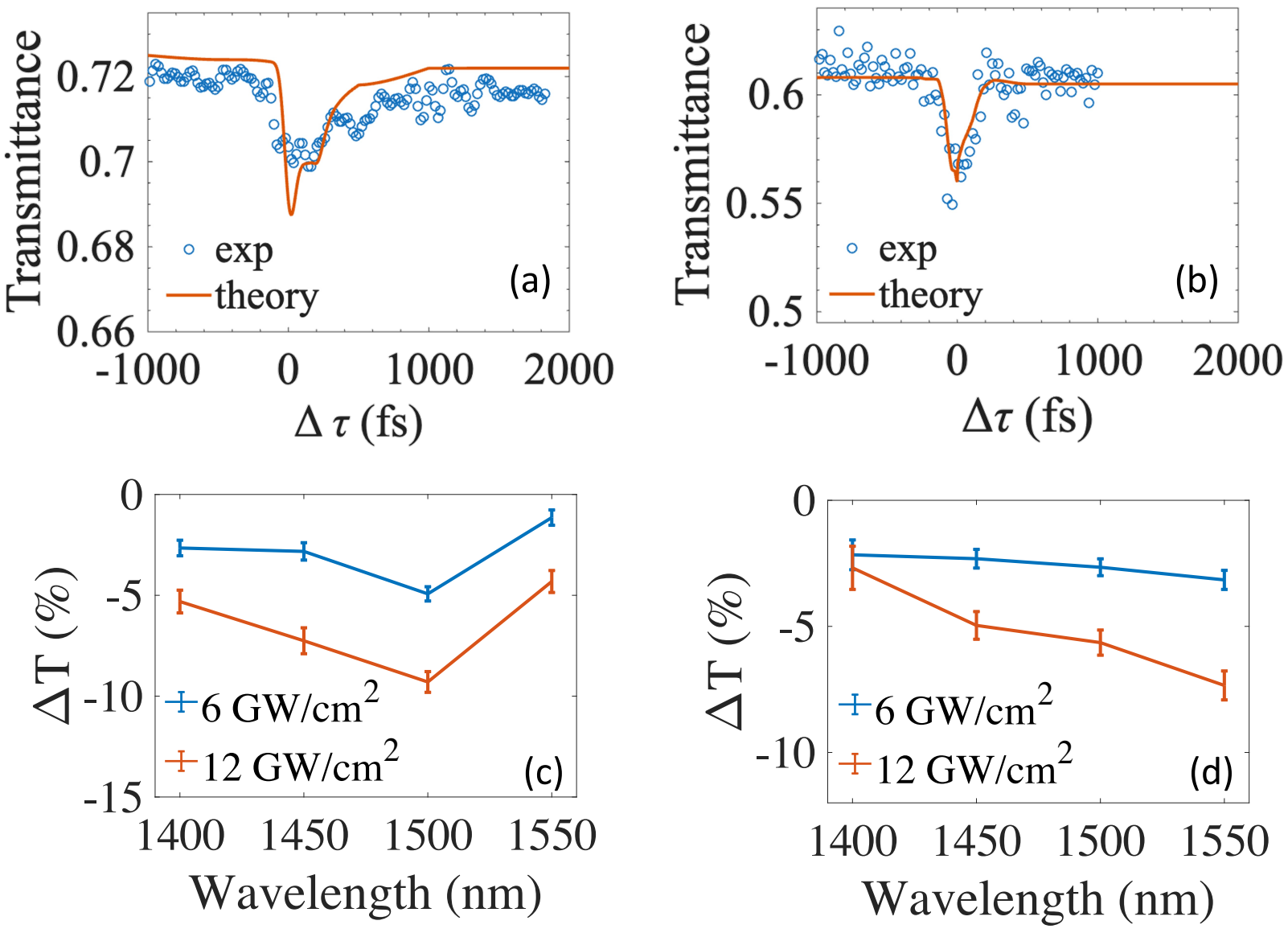

Figure 3 - Nonlinear characterisation of PEDOT:PSS films (PP stands for pristine PEDOT:PSS; and PPEG stands for PEDOT:PSS doped with EG). Transient transmittance curves as a function of $\Delta\tau$, and the associated theoretical curves for both (a) PP and (b) PPEG samples for a pump and probe wavelength tuned at $\lambda = 1500nm$. Ultrafast transient behaviour is recorded for both PP and PPEG samples with associated excitation and relaxation time constants respectively equal to $\tau_{ex,PP} = 100\ fs$; $\tau_{re,PP} = 700\ fs$; $\tau_{ex,PPEG} = 90\ fs$; $\tau_{re,PPEG} = 100\ fs$, respectively; Transmittance modulation (in percentage) as a function of wavelength for different pump powers for (c) PP and (d) PPEG.

## Discussion

### *Doping-controlled ultrafast refractive-index dynamics*

The time-resolved measurements reveal a pronounced ultrafast nonlinear response in both PP and PPEG samples, characterized by sub-picosecond dynamics and strong transient absorption, which implies a sizeable refractive-index modulation near the ENZ region. We note that this response is not fixed by the material class alone, but depends strongly on the doping state of the polymer. This is directly shown in Figure 4 (a) and (b), where we retrieve the temporal evolution of the pump-induced refractive-index change for pristine PEDOT:PSS and EG-treated PEDOT:PSS. In both samples, optical excitation produces a decrease in the real part of the refractive index and an increase in the imaginary part, corresponding to a transient reduction of the phase accumulation accompanied by enhanced optical loss. However, the strength and temporal profile of the modulation are strongly doping-dependent. The pristine PP film shows a slightly larger refractive-index change, but relaxes on a slower timescale [Figure 4(a)]. In contrast, the doped PPEG film exhibits a recovery time approximately seven times shorter than PP [Figure 4(b)], revealing that chemical doping primarily acts to accelerate the nonlinear response and extend the effective modulation bandwidth.

To shed light on these dynamics, we developed a hydrodynamic-Maxwell model of the pump-probe interaction inside the films. This framework builds on approaches previously used to describe ultrafast nonlinearities in transparent conducting oxides, where the nonlinear response arises from the coupled evolution of electromagnetic fields and carrier motion in the ENZ regime[69]. In contrast to simplified descriptions based on an externally imposed time-dependent refractive index, the hydrodynamic-Maxwell approach calculates the material response self-consistently from the coupled dynamics of the optical fields and the carrier system. It therefore captures the interplay between transient conductivity, carrier damping, nonlinear polarization, absorption, and the full vectorial propagation of pump and probe fields. The model is adapted here to the distinct physics of organic conducting polymers. In inorganic TCOs, the ENZ nonlinearity is commonly associated with intraband excitation of electrons, carrier heating, and intensity-dependent changes in effective mass or plasma frequency. PEDOT:PSS, by contrast, is a p-type organic conductor in which the optical response is governed by holes, free-carrier transport, polaronic and bipolaronic states, and doping-dependent scattering. We therefore describe the nonlinear response through a transient redistribution of carrier density and conductivity, rather than through the effective-mass renormalization typically invoked for TCOs. This modification preserves the hydrodynamic structure of the model while accounting for the dominant physical processes in PEDOT:PSS (see Methods section and Supplementary Note 5 for model details). The pump modifies the carrier distribution and damping rate, producing a transient change in the complex dielectric function. The probe then samples this nonequilibrium dielectric state, allowing the temporal evolution of the refractive index to be retrieved. The calculated dynamics is in excellent agreement with the experimentally observed trends in Figure 4(a) and (b), including the higher level of modulation and faster recovery of the EG-treated film. In particular, the model captures the approximately seven-fold shortening of the relaxation dynamics in PPEG compared with PP, in agreement with the measured mobility and carrier-density values reported in Table 1 and Supplementary Note 3. The nonlinear response time decreases from approximately 700 fs in PP to about 100 fs in PPEG, indicating that the enhanced electrical transport properties of the treated film play a central role in accelerating the ultrafast optical response. This acceleration can also be derived from the markedly different charge transport properties of the two films. PPEG exhibits a hole mobility of 1.53 $cm^2$ $V^{-1}$ $s^{-1}$, more than two orders of magnitude larger than that of PP, together with a carrier concentration of $1.1 \times 10^{20} cm^{-3}$, approximately four times higher than in the pristine film. The higher mobility facilitates faster carrier redistribution after optical excitation, while the increased carrier density strengthens the collective carrier response and reduces the characteristic timescale for screening and relaxation. The combined experimental and theoretical results therefore establish a direct link between doping-enhanced transport, faster refractive-index recovery, and increased nonlinear bandwidth.

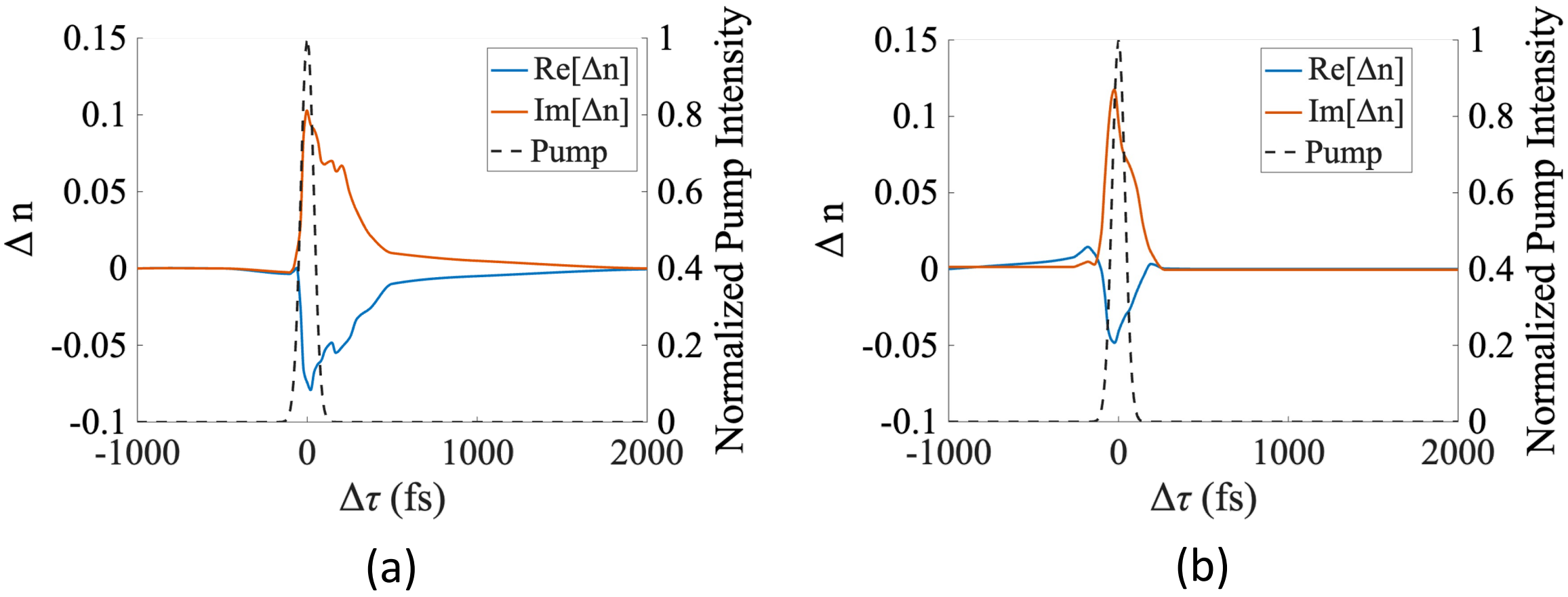

Figure 4 - Time evolution of the maximum of the nonlinear refractive index changes inside the films. The variation of both real (blue lines) and imaginary (red lines) part of the complex refractive index is plotted as a function of the pump-to-probe delay for (a) PP and (b) PPEG samples. As temporal reference, the normalized intensity profile of the pump is also reported (dashed black curves).

## ***Effective nonlinear susceptibility and dynamic figures of merit***

To quantify the nonlinear response beyond a single dispersionless Kerr coefficient, we retrieve the effective complex third-order susceptibility from the combination of time-resolved measurements and numerical modelling. This procedure follows the rationale of numerical ellipsometry approaches, where nonlinear optical coefficients are extracted from the computed fields and polarizations inside the material rather than inferred from simplified intensity-dependent transmission fits. This distinction is particularly important in ENZ media, where absorption, dispersion, field enhancement, and thin-film interference are strongly coupled.

The extracted values, which are estimated from the modulation of the refractive index at the 0 delay point, confirm that both PP and PPEG films belong to the class of highly nonlinear transparent conducting materials. These values are comparable to, and in many reported cases larger than, those typically measured in inorganic ENZ materials such as ITO and AZO under near-ENZ excitation conditions[48,53,70]. However, the broader implication of our results is not simply the large magnitude of $\chi^{(3)}$. For time-varying photonics, the relevant performance metrics extend beyond the mere value of $\chi^{(3)}$ or $n_2$, and include the magnitude of the induced refractive-index change, recovery time, nonlinear bandwidth, optical loss, reversibility, and damage tolerance under comparable excitation conditions. This perspective is summarized in Table 1, where we compare the key parameters of PP and PPEG, measured directly in this work, with representative TCO platforms such as AZO and ITO using literature values. These include third-order susceptibility, excitation and relaxation times, carrier mobility and concentration, and laser-damage threshold. While comparisons across different studies are inherently challenging, we restrict the comparison to thin films below 1 µm and to optical excitation near the ENZ region with sub-picosecond pulses, which provides a meaningful reference point. We also note that some parameters, especially the nonlinear susceptibility of ITO, vary substantially across the literature, with reported values ranging from approximately $10^{-17}$ to $10^{-21}\ \mathrm{m^2/V^2}$, depending on material preparation, excitation wavelength, pulse duration, retrieval method, and experimental geometry[48,71,72].

Within these limitations, PEDOT:PSS exhibits effective nonlinear susceptibilities that are at least comparable to those of established TCOs, while maintaining ultrafast ON/OFF dynamics on the order of a few hundred femtoseconds. The most distinctive feature, however, is that the response time can be strongly modified by doping. This distinguishes PEDOT:PSS from a passive organic analogue of TCOs and instead identifies it as a chemically tailorable nonlinear medium in which the speed and strength of refractive-index modulation can be engineered through material processing.

| Nonlinear performance comparison | $\lambda_{ENZ}$ (nm) | $\chi^{(3)}$ ($m^2/V^2$) | $\tau_{ex}$ (fs) | $\tau_{re}$ (fs) | $\mu$ ($cm^2\ V^{-1}\ s^{-1}$) | N ($cm^{-3}$) | $D_T$ ($GW\ cm^{-2}$) |
| --- | --- | --- | --- | --- | --- | --- | --- |
| PP | 1565 | $(-2.6 + 0.9i) \times 10^{-18}$ | 100 | 700 | 0.007 | $2.7x10^{19}$ | 12-12.5 @10Hz |
| PPEG | 1460 | $(-3.1 + 0.7i) \times 10^{-18}$ | 90 | 100 | 1.53 | $1.1x10^{20}$ | 12-20 @10Hz |
| AZO | 1300 | $(3.5 + 1.5i) \times 10^{-19}$ [53] | 75 [66] | 100 [66] | 46 [73] | $6x10^{20}$ [73] | $>2x10^{3}$ @1kHz[58] |
| ITO | 1240 | $(1.6 + 0.5i) \times 10^{-19}$ [72] | 200 [57] | 360 [57] | 36.8 - 47.2 [70] | $5.8x10^{20}$ [70] | $\approx 3x10^{3}$ @1kHz[71] |

Table 1 - PEDOT:PSS and TCO films nonlinear properties. The table reports several key performance associated with nonlinear dynamics in the vicinity of the ENZ region such as third order susceptibility, excitation and relaxation time constants, carrier mobility, charge density and damage thresholds. PP and PPEG samples parameters are compared with ITO[57,70-72] and AZO[53,58,66,73] thin films.

### ***Damage threshold and comparison with TCO platforms***

The comparison with inorganic ENZ materials also highlights a critical practical limitation of organic conductors: their lower laser-damage threshold. In our measurements, the damage thresholds of both PP and PPEG are approximately two orders of magnitude lower than values typically reported for TCOs under broadly comparable ultrafast excitation conditions. This reduced tolerance is largely attributable to the organic nature of the material and is consistent with previous reports on laser-induced damage in conducting polymers. At the same time, laser-damage thresholds reported for organic and inorganic ENZ films are highly sensitive to pulse duration, repetition rate, excitation wavelength, beam size, film thickness, substrate, heat dissipation, and the specific criterion used to define damage. Therefore, values collected from the literature should be interpreted as indicative benchmarks rather than direct one-to-one comparisons. Finally, while ultrabroadband few-cycle experiments have been reported in TCOs[65], the ultimate nonlinear material bandwidth of PEDOT:PSS remains to be determined. The sub-100 fs response retrieved for PPEG suggests that organic conducting polymers can approach the timescales required for ultrafast time-varying photonics, but dedicated measurements with broader pump spectra and shorter pulses will be needed to establish the intrinsic response limit of the material.

### ***Complementarity between organic conductors and inorganic ENZ materials***

The comparison with TCOs proposed in Table 1 should not be interpreted as a simple competition between material classes. Although TCOs and PEDOT:PSS can exhibit comparable refractive-index time gradients in absolute terms, they are inherently complementary. TCOs are typically n-type materials whose nonlinear response is governed by electron dynamics, whereas PEDOT:PSS is an effective p-type conductor dominated by hole transport, polaronic states, and doping-dependent conductivity. This distinction leads to different carrier relaxation pathways and, in our retrieval, to complex susceptibilities with opposite sign relative to conventional n-type ENZ platforms.

This complementarity is especially relevant for transparent and high-speed photonic architectures. Current n-type TCOs offer excellent electrical and optical performance, but the lack of equally efficient p-type transparent conducting counterparts limits the realization of fully transparent optoelectronic and photonic devices.

On the other hand, n-type doped organic mixed ionic-electronic conductors, such as poly(benzimidazobenzophenanthroline):poly(ethyleneimine) (BBL:PEI), still do not match the electrical performance of established TCOs[74]. In this context, the demonstration of high-conductivity PEDOT:PSS with ultrafast nonlinear optical response opens opportunities for hybrid architectures that combine the advantages of inorganic and organic transparent conductors. Such hybrid systems could exploit both electron- and hole-dominated ENZ nonlinearities, distinct relaxation dynamics, and independently tunable ENZ wavelengths. Rather than replacing TCOs, PEDOT:PSS can complement them by adding chemical processability, mechanical flexibility, and p-type ultrafast optical functionality. This expands the design space for transparent circuits, flexible photonic devices, sensors, and light-based information-processing systems.

Finally, we note that the approach demonstrated here is not limited to PEDOT:PSS. The same strategy could be extended to other conjugated polymers, including P3HT, DPP-based systems, and emerging p-type or n-type organic semiconductors, where side-chain engineering, solvent selection, crystallinity, and morphology control play decisive roles in determining carrier mobility and optical response[75]. Taken together, these results identify organic conducting polymers as a flexible and broadly tunable platform for engineering ultrafast nonlinearities in solution-processable ENZ materials.

## Conclusion

We investigated the ultrafast nonlinear response of PEDOT:PSS films and compared it to some key performance parameters of TCOs in their respective ENZ regions. Rather than focusing solely on the magnitude of the nonlinear coefficient, our work shows how material doping can be used to tailor the temporal dynamics of the refractive-index modulation in an organic ENZ platform. By using a degenerate pump-probe approach, we recorded a modulation of the transmitted probe power of around 10% for a PEDOT:PSS film doped with EG with pump intensities as low as 6 $GW/cm^2$ (~540 $\mu J/cm^2$). Such transient effect is ultrafast in nature, with an overall ON/OFF time of about 190 fs. We also found that the introduction of dopants like EG in the PEDOT:PSS matrix allows for a 7-fold reduction in the relaxation time, demonstrating, for the first time, that chemical processing can accelerate the nonlinear recovery and increase the effective modulation bandwidth. From our pump-probe experiments and hydrodynamic modelling, we estimate an effective third-order nonlinear susceptibility of $10^{-18}$ $m^2/V^2$, placing PEDOT:PSS among highly nonlinear transparent conducting materials, though with an opposite sign with respect to conventional n-type TCOs and a lower damage threshold. We note that while TCOs and PEDOT:PSS may exhibit comparable refractive-index time gradients, their differing electronic characters, i.e., n-type for TCOs and p-type for PEDOT:PSS, result in complementary nonlinear optical properties. This opens opportunities to hybrid architectures that exploit their synergies rather than treating them as competing platforms. In this context, PEDOT:PSS should not be viewed simply as an organic replacement for TCOs, but as a chemically tailorable p-type platform that complements inorganic ENZ materials. Our results in fact not only establish PEDOT:PSS as a viable p-type transparent conductor for ultrafast photonics but also as a key enabler for integrated, flexible, and transparent optoelectronic devices. Finally, the methodology applied here can be extended to a wider class of conjugated polymers, where molecular design and processing conditions allow fine-tuning of optical and electronic behavior, potentially expanding the material toolbox for next-generation ultrafast time-varying photonic and optoelectronic technologies.

## Methods

### *Fabrication of PEDOT:PSS films*

*Materials*: PEDOT:PSS (Clevios PH500) was purchased from Heraeus and filtered with a 0.22 μm cellulose filter. Ethylene glycol (EG) was acquired from Sigma-Aldrich and was used without further purification.

*Substrate*: Glass slides were cleaned by sonication in acetone, isopropyl alcohol, and deionized water, followed by drying and UV ozone cleaning.

*Polymer Blend Preparation*: No subsequent processing has been done for the pristine PEDOT:PSS (PP), while for sample PEDOT:PSS/EG (PPEG), the polymer was mixed with 5 vol% ethylene glycol. We note that the addition of EG to PEDOT:PSS formulations significantly enhances the electrical conductivity of the films, with a relevant increase observed as early as 5 vol%. Further increasing the EG content beyond 10 vol% yields minimal additional gains in conductivity. This improvement in electronic conductivity, however, comes at the cost of reduced ionic mobility. Pristine PEDOT:PSS films (0 vol% EG) exhibit the highest ionic mobility but suffer from poor electronic conductivity. On the other hand, formulations with 50 vol% EG achieve maximum conductivity but display significantly diminished ionic mobility. This trade-off directly affects device performance. We therefore compared 0 vol% with 5 vol% since the latter has been demonstrated to have the highest transconductance and provides an optimal balance between conductivity and mobility[74].

*Process*: For both films the solution was spin-coated at 2000 rpm for 30 seconds. Before spin coating, the sample was treated with UV ozone for 5 minutes. The thickness of the films depends on the spin coating parameters and the number of layers applied. Specifically, both samples were prepared by spin-coating the solution for the first layer, followed by annealing at 50 °C for 5 minutes. A second layer was then applied through spin coating, followed by another 5-minute annealing step at 50 °C. A third layer was subsequently spin-coated, and the sample was finally annealed at 140 °C for 30 minutes. This resulted in a total thickness of 136 nm for the PP sample and 170 nm thickness for the PPEG sample. The topography of the films was also investigated with AFM (Park NX10) in non-contact mode (cantilever AC160TS) - see Supplementary Note 4.

## ***Material Characterization***

### ***Ellipsometric modelling and dielectric-function extraction***.

Spectroscopic ellipsometry measurements were performed using a J.A. Woollam VASE ellipsometer over the wavelength range 350-1700 nm, at multiple angles of incidence. The measured $\Psi$ and $\Delta$ spectra were analysed using a multilayer optical model describing the sample as an air/roughness/film/substrate stack. The substrate was modelled using an independently determined Cauchy dispersion, while the dielectric response of the film was parameterized by a Drude contribution, accounting for the free-carrier response in the near-infrared, combined with Lorentz oscillators constrained to describe higher-energy interband transitions. To account for the non-ideal surface morphology, an effective roughness layer was included on top of the film and modelled using a Bruggeman effective-medium approximation consisting of a 50:50 mixture of void and film material. The thickness of this roughness layer was constrained to values compatible with independent morphology measurements performed on the same samples (see Supplementary Note 4), thereby preventing unphysical compensation between optical constants and interface structure. The film and roughness thickness, Drude parameters, and Lorentz oscillator strengths, broadenings and resonance energies were optimized simultaneously by minimizing the weighted residuals between measured and calculated ellipsometric spectra. The complex dielectric function was then extracted from the best-fit optical model (see Supplementary Note 2).

### ***Linear Characterization***

Linear transmittance spectra of samples PP and PPEG were measured with the spectroscopy setup described in Supplementary Note 1: a halogen-tungsten lamp (Thorlabs SLS201/M) provides a broadband white-light probe, which is focused onto the sample surface by a 200 mm focal length lens (Thorlabs LA1708). After the interaction with the sample, the transmitted probe is collimated by a second lens (Thorlabs LA4102) and then sent to a spectrometer (Ocean Optics Nirquest 512) for detection.

### ***Nonlinear Characterization***

A near-normal ($\theta < 5°$) incidence pump-probe setup (see Figure 1) is employed to investigate the transient nonlinear transmission and absorption properties of the two films PP and PPEG. The laser system utilized for the nonlinear characterization is a Ti:sapphire-pumped optical parametric amplifier (OPA), which operates at a repetition rate of 10 Hz and provides a tunable wavelength range from 1100 - 1600 nm with a pulse duration of 90 fs (full-width at half-maximum, FWHM). The experiments are conducted at wavelengths in proximity of the ENZ spectral window of the samples, so that the nonlinear dynamics could be fairly compared with the numerous experiments performed on TCOs[62-66]. After the OPA the laser pulse is directed through a 90/10 beamsplitter, dividing it into an intense pump beam and a weaker probe beam. The pump arm incorporates a variable attenuator to control the power level, allowing adjustment to $GW/cm^2$ intensities, while a secondary attenuator is positioned in the probe arm to minimize power and prevent nonlinear effects induced by the probe itself. A delay stage in the probe arm allows for temporal overlap control between the pump and probe pulses. The focusing optics consist of an f = 500 mm lens for the pump beam, and an f = 200 mm lens for the probe beam, yielding focused spot sizes of 2 mm and 400 µm, respectively. To characterize the nonlinear absorption and transmission as a function of intensity and delay, near-infrared (NIR) calibrated photodiodes are used to measure the probe intensity before and after interaction with the samples. Additionally, a reference photodiode is used to continuously monitor the pump beam. All photodiode signals are extracted via 99/1 beam samplers and are recorded using an oscilloscope for subsequent analysis.

### ***Hydrodynamic model of doping-controlled refractive-index dynamics***

To connect the measured pump-probe response to the underlying refractive-index dynamics, we developed a hydrodynamic-Maxwell model for organic conducting polymers. The model builds on the hydrodynamic formalism previously developed for ENZ materials and transparent conducting oxides[69] but is modified here to describe the distinct nonlinear response of PEDOT:PSS. In particular, the model describes the pump-probe interaction through the coupled evolution of the electromagnetic fields, the mobile-hole polarization, and localized polaronic and bipolaronic contributions. Importantly, the transient refractive-index modulation is not imposed externally through a prescribed time-dependent permittivity but is retrieved from the nonlinear carrier dynamics calculated by the model. A detailed description of the hydrodynamic-Maxwell formalism and parameter extraction is provided in Supplementary Note 5. The linear optical response of each film is first constrained by the dielectric function retrieved from spectroscopic ellipsometry and fitted with a Drude-Lorentz model. In this description, the Drude contribution accounts for mobile holes in the conducting domains, while the Lorentz oscillators describe localized polaronic and bipolaronic absorption bands. The equilibrium carrier density, mobility-related damping, resonance frequencies, and oscillator strengths obtained from the linear characterization are then used as input parameters for the time-domain calculations. A key difference with respect to hydrodynamic models commonly used for inorganic transparent conducting oxides lies in the physical origin of the nonlinear plasma response. In TCOs, ultrafast ENZ nonlinearities are often described through intraband carrier heating and intensity-dependent effective-mass renormalization[69]. PEDOT:PSS is instead an effective p-type organic conductor, where optical excitation modifies the mobile-hole population, transient conductivity, damping rate, and polaronic-state distribution. We therefore keep the effective mass fixed and introduce an intensity-dependent hole density, so that the nonlinear contribution enters through the carrier-density term of the Drude response.

## Author Contribution Statement

M. A. V. and M.F. developed the idea for this study. M. A. V., D.d.C., P. F., L.C. and M. S. performed theoretical studies and numerical simulations. P. F. and A. T. designed and performed the linear characterization experiments. W. J., S. S. and M. F. performed the nonlinear characterization experiments. F. T., V. M. D. and Z. M. K.-V. performed samples fabrication, AFM measurements and electrical characterization. M.B. and M.G. performed ellipsometric measurements and dielectric constant fitting on the samples. All authors contributed to writing and editing the manuscript.

## Consent for publication

Not Applicable.

## Competing Interests

The authors declare no competing interests.

## Availability of data and materials

The data that support the findings of this study are available from the corresponding author upon reasonable request.

## Acknowledgements

M.A.V, D.d.C. and L.C. acknowledge financial support from NATO Science for Peace and Security program (Grant no. 5984). P.F., D.d.C. and C.D.A. acknowledge financial support from the Next Generation EU project “Smart Metasurfaces Advancing Radio Technology (SMART)”, CUP E63C22002040007. M.F. wishes to acknowledge financial support from EPSRC project ID: EP/X035158/1, AFOSR (EOARD) under Award No. FA8655-23-1-7254, and UKRI - OPP640: UK-Canada Quantum for Science - project APP47830.

## Funding

NATO SPS G5984;
Next Generation EU CUP E63C22002040007;
EPSRC EP/X035158/1
AFOSR (EOARD) FA8655-23-1-7254
UKRI - OPP640: UK-Canada Quantum for Science - project APP47830